\documentclass{article}
\usepackage{graphicx} % Required for inserting images
\usepackage{amsmath,amsthm}
\usepackage[hmargin=1.1in,vmargin=1in]{geometry}
\usepackage[hidelinks,pdfusetitle]{hyperref}

\newtheorem{corollary}{Corollary}

\newcommand{\gc}{\gamma_{\mathrm{cer}}}
\newtheorem{theorem}{Theorem}

\usepackage{tikz}

\usepackage{float}
\floatstyle{ruled}
\newfloat{algorithm}{htbp}{loa}
\floatname{algorithm}{Algorithm}

\title{Inapproximability and hardness of certified domination}
\author{
    Piotr Lange\\
    \small Faculty of Electronics, Telecommunications and Informatics\\
    \small Gdańsk University of Technology\\
    \small Narutowicza 11/12, 80-233 Gdańsk, Poland\\
    \small \texttt{piotr.lange@student.pg.edu.pl}
}

\date{December 2026}

\begin{document}

\maketitle

\begin{abstract}
We say a dominating set $D$ is certified if every vertex in $D$ has either zero or at least two neighbors outside $D$. For a graph $G$, the minimum cardinality of such a set is called its certified domination number. We prove that, for every fixed $0<\varepsilon<1$, the certified domination number cannot be approximated within $(1-\varepsilon)\ln n$ in polynomial time unless $\mathrm{P}=\mathrm{NP}$, even for star-convex bipartite graphs of diameter three and split graphs of diameter two. The same bound holds for classical, connected and total domination on both graph classes. Moreover, we prove that it is NP-hard to distinguish graphs whose certified domination number equals their domination number from those for which the ratio of these numbers is arbitrarily close to two, even for connected star-convex bipartite graphs of radius at most three.\\[2mm]
\end{abstract}

\section{Introduction}

Let $G$ be a finite simple graph of order $n$ with vertex set $V(G)$ and edge set $E(G)$. For every $v\in V(G)$, let $N_G(v)$ and $N_G[v]$ denote its
open neighborhood and closed neighborhood, respectively. The degree of a vertex $v$ is denoted by $d_G(v)$, and the minimum degree of $G$ is denoted by $\delta(G)$.

A vertex of degree one is called a \emph{leaf}. A vertex adjacent to at least one leaf is called a \emph{support}, and a support adjacent to exactly one leaf is called a \emph{weak support}. For a connected graph $G$, its diameter and radius are denoted by $\operatorname{diam}(G)$ and $\operatorname{rad}(G)$, respectively.

A graph $G$ is called \emph{bipartite} if $V(G)$ can be partitioned into two independent sets and \emph{split} if $V(G)$ can be partitioned into a clique and an independent set. A bipartite graph $G$ is called \emph{star-convex} if there exist a bipartition $(A,B)$ of $G$ and a star $T$ with vertex set $B$ such that $N_G(v)$ induces a subtree of $T$ for every $v\in A$.

A set $D\subseteq V(G)$ is called a \emph{dominating set} of $G$ if every vertex of $V(G)\setminus D$ has a neighbor in $D$. The minimum cardinality of a dominating set of $G$ is called the \emph{domination number} of $G$ and denoted by $\gamma(G)$. A dominating set $D$ of a graph $G$ is called \emph{connected} if $D$ induces a connected subgraph of $G$ and \emph{total} if every vertex of $G$ has a neighbor in $D$.

Dettlaff et al.~\cite{dettlaff2020} introduced the notion of \emph{certified domination}. A dominating set $D$ of $G$ is called a \emph{certified dominating set} of $G$ if every vertex of $D$ has either zero or at least two neighbors in $V(G)\setminus D$. Equivalently, if $D$ is a dominating set of $G$, then
\[
  D\text{ is certified} \iff
  |N_G(v)\setminus D|\ne 1
  \qquad\text{for every }v\in D.
\]
The minimum cardinality of a certified dominating set of $G$ is called the \emph{certified domination number} of $G$ and denoted by $\gc(G)$. Dettlaff et al.~\cite{dettlaff2020} showed that for every graph $G$,
\[
  \gamma(G)\le\gc(G)\le 2\gamma(G),
\]
and that both bounds are sharp. Moreover, Dettlaff et al.~\cite[Corollary~3.4]{dettlaff2020} proved that if $G$ has $k$ weak supports, then
\[
  \gc(G)\le\gamma(G)+k.
\]
In particular, the domination and certified domination numbers are equal for every graph without weak supports.

We consider the following minimization problem.
\par\smallskip
\begingroup
\setlength{\fboxsep}{6pt}
\noindent\fbox{%
\begin{minipage}{\dimexpr\linewidth-2\fboxsep-2\fboxrule\relax}
\underline{\textsc{Certified Dominating Set}}\par\smallskip
\begin{tabular}{@{}ll@{}}
\textbf{Input}  & A graph $G$.\\
\textbf{Output} & A certified dominating set $D$ of $G$ such that $|D|=\gc(G)$.
\end{tabular}
\end{minipage}%
}
\endgroup
\par\smallskip
\noindent
A $\rho(n)$-approximation algorithm for this problem returns a certified dominating set $D$ of $G$ such that
\[
  \gc(G)\le |D|\le \rho(n)\gc(G).
\]
We define \textsc{Dominating Set}, \textsc{Connected Dominating Set} and \textsc{Total Dominating Set} analogously. In the second case we assume that $G$ is connected, and in the third case we assume that $G$ has no isolated vertices.

For each problem, given $G$ and an integer $k>0$, we formulate its decision version by asking whether the optimum is at most $k$.

In this paper, we investigate two computational problems concerning certified domination. In Section~\ref{sec:inapprox}, we establish a logarithmic inapproximability result for \textsc{Certified Dominating Set}, even for star-convex bipartite graphs and split graphs of restricted diameter. The construction in the corresponding proof also gives an inapproximability guarantee for classical, connected, and total domination for the same class of graphs, strengthening several known results. In Section~\ref{sec:equality}, we show that for every fixed $0<\varepsilon<1$, it is NP-hard to distinguish graphs satisfying $\gc(G)=\gamma(G)$ from those satisfying $\gc(G)>(2-\varepsilon)\gamma(G)$. The latter result holds even for connected star-convex bipartite graphs of radius at most three.

\section{Inapproximability of certified domination}\label{sec:inapprox}
Kumar et al.~\cite[Theorems~4 and~5]{kumar2022} proved that deciding whether $\gc(G)\le k$ is NP-complete for split graphs and for star-convex bipartite graphs.

We show that the logarithmic lower bound for the classical dominating set problem~\cite[Theorem~7.2]{lieskovsky2023} also holds for certified domination, even on the restricted graph classes considered in~\cite[Theorems~4 and~5]{kumar2022}.

\begin{theorem}\label{thm:inapprox}
For every fixed $\varepsilon\in(0,1)$, \textnormal{\textsc{Certified Dominating Set}} cannot be approximated within $(1-\varepsilon)\ln n$ in polynomial time unless $\mathrm{P}=\mathrm{NP}$. This holds even for star-convex bipartite graphs of diameter three and for split graphs of diameter two.
\end{theorem}

\begin{proof}
Fix $\varepsilon\in(0,1)$ and choose an integer $r\ge 4$ sufficiently large so that
\[
  (1-\varepsilon)\left(1+\frac1r\right)\left(1+\frac4r\right)<1-\frac1r.
\]
For contradiction, suppose that a polynomial-time $(1-\varepsilon)\ln n$-approximation algorithm $\mathcal A$ exists for certified domination on either of the two graph classes from the statement of the theorem. We show that $\mathcal A$ gives a polynomial-time $(1-1/r)\ln N$-approximation algorithm for \textsc{Dominating Set} on graphs of order $N$.

Since $\gamma$ is additive over connected components and the approximation factor is nondecreasing in the order of the graph, it is sufficient to consider connected graphs. Let $F$ be such a graph of order $N$.

If $\gamma(F)<r$, then one can find a minimum dominating set of $F$ in polynomial time by checking all subsets of $V(F)$ of cardinality less than $r$. Therefore, we may assume that $\gamma(F)\ge r$. 

Moreover, since $r$ is fixed, both inequalities
\[
 2r\le\ln N \qquad\text{and}\qquad 2\ln N\le N^{1/r}
\]
hold for all sufficiently large $N$. For smaller $N$, the problem can be solved by exhaustive search.

Put $s=\lceil N^{3/r}\rceil$. For every $v\in V(F)$, introduce $s$ vertices
$v_1,\ldots,v_s$. Let
\[
 B_i=\{v_i:v\in V(F)\}\quad(1\le i\le s),\qquad
 P=\{p_{ij}:1\le i<j\le s\}.
\]
Construct a bipartite graph $G$ with partite sets
$A=\{a_v:v\in V(F)\}\cup P$ and $B=\{z\}\cup\bigcup_{i=1}^{s}B_i$, where
\[
 N_G(a_v)=\{z\}\cup\{u_i:u\in N_F[v],\ 1\le i\le s\},\qquad
 N_G(p_{ij})=\{z\}\cup B_i\cup B_j.
\]

Let $T$ be the star with vertex set $B$ and center $z$. For every $w\in A$, the set $N_G(w)$ contains $z$ and hence induces a subtree of $T$. Thus $G$ is a star-convex bipartite graph.

Finally, construct $G'$ from $G$ by adding all edges between distinct vertices of $A$. Then $A$ is a clique and $B$ is independent, so $G'$ is a split graph.

Any two vertices of $A$ have $z$ as a common neighbor and any two vertices of $B$ have some $p_{ij}$ as a common neighbor. Since every vertex of $B$ has a neighbor in $A$, it follows that $\operatorname{diam}(G)\le 3$ and $\operatorname{diam}(G')\le 2$. Let $v\in V(F)$ and $u\in N_F[v]$. Since the vertices $p_{12}$ and $u_3$ are not adjacent in either graph and belong to different partite sets of $G$, it follows that $p_{12}za_vu_3$ and $p_{12}a_vu_3$ are shortest paths in $G$ and $G'$, respectively (see Figure~\ref{fig:copies}). Consequently,
\[
 \operatorname{diam}(G)=3,\qquad \operatorname{diam}(G')=2.
\]

\begin{figure}[htbp]
\centering
\begin{tikzpicture}[x=1.1cm,y=0.65cm,
  vertex/.style={circle,draw,fill=white,inner sep=0pt,minimum size=5pt}]
  \node[vertex,fill=black,label=above:$a_v$]  (a)  at ( 0, 2) {};
  \node[vertex,fill=black,label=below:$p_{12}$] (p) at ( 0,-2) {};
  \node[vertex,label=left:$z$]     (z)  at (-3, 0) {};
  \node[vertex,label=left:$u_1$]   (u1) at (-1, 0) {};
  \node[vertex,label=right:$u_2$]  (u2) at ( 1, 0) {};
  \node[vertex,label=right:$u_3$]  (u3) at ( 3, 0) {};

  \draw (a)--(z)--(p) (a)--(u1)--(p) (a)--(u2)--(p) (a)--(u3);
  \draw[dashed] (a)--(p);
\end{tikzpicture}
\caption{Part of $G$ for $u\in N_F[v]$. The vertices of $A$ are black. The additional dashed edge exists in $G'$.}
\label{fig:copies}
\end{figure}
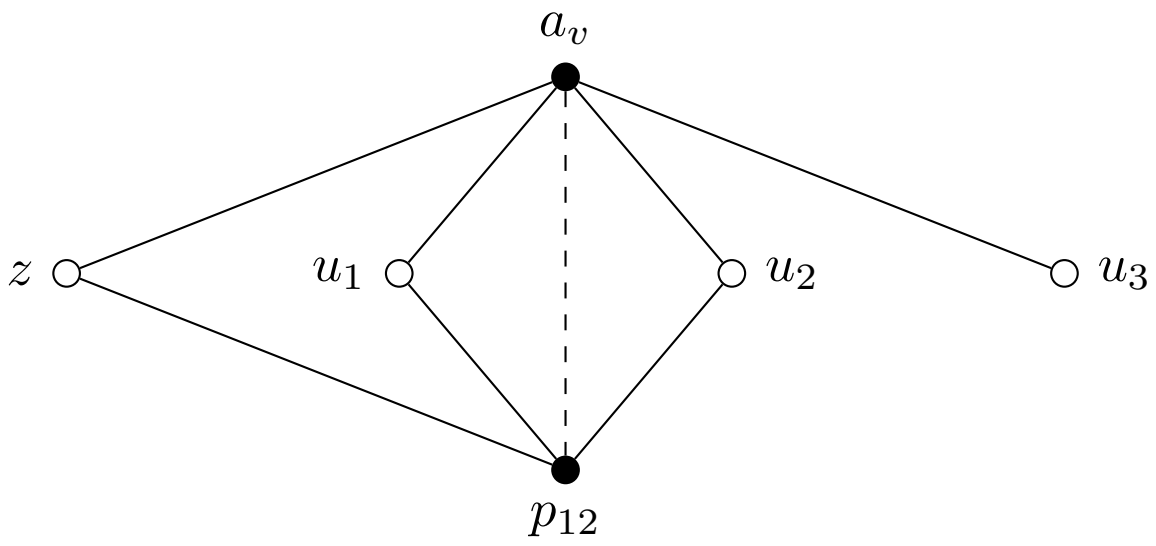

Both graphs can be constructed in polynomial time. Moreover, since $3\le s\le N$, it follows that
\[
 n=|V(G)|=|V(G')|=N(s+1)+\binom{s}{2}+1
      \le 2Ns\le 4N^{1+3/r}\le N^{1+4/r}.
\]

Let $C$ be a minimum dominating set of $F$. For every $u\in V(F)$ it holds that $N_F[u]\cap C\ne\emptyset$, and hence the set $\{a_v:v\in C\}\cup\{z\}$ is a dominating set of $G$. Moreover, $d_G(u_i)=s-1+|N_F[u]|$ and every vertex of $A\cup\{z\}$ has degree at least $s$. It follows that $\delta(G')\ge\delta(G)\ge s$. Since neither $G$ nor $G'$ has a weak support, by Corollary~4.1 of~\cite{dettlaff2020} it holds that
\[
 \gc(G')=\gamma(G')\le\gamma(G)=\gc(G)\le \gamma(F)+1.
\]

Apply $\mathcal A$ to $G$ in the star-convex bipartite case and to $G'$ in the split case. Let $D$ be the obtained certified dominating set. Since $\gamma(F)\ge r$ and $n\le N^{1+4/r}$, in both cases, it holds that
\[
 |D|\le(1-\varepsilon)(\gamma(F)+1)\ln n
 \le (1-\varepsilon)\left(1+\frac1r\right)\left(1+\frac4r\right)\gamma(F)\ln N
 <\left(1-\frac1r\right)\gamma(F)\ln N.
\]

We now prove that, knowing $D$, one can obtain a dominating set of $F$ of cardinality at most $(1-1/r)\gamma(F)\ln N$ in polynomial time.

Put $S=\{v\in V(F):a_v\in D\}$. If $S$ is a dominating set of $F$, then
\[
 |S|\le |D|<\left(1-\frac1r\right)\gamma(F)\ln N,
\]
and hence we can simply return $S$.

Otherwise, there exists a vertex $u\in V(F)$ such that $N_F[u]\cap S=\emptyset$. Therefore, no vertex $a_v\in D$ is adjacent to any of $u_1,\ldots,u_s$. Since $D$ is a dominating set, each $u_i$ either belongs to $D$ or has a neighbor in $D\cap P$. Moreover, each vertex $p_{ij}$ is adjacent to exactly two vertices from among $u_1,\ldots,u_s$, namely $u_i$ and $u_j$. It follows that
\[
 \begin{aligned}
 N^{3/r}\le s
 &\le |D\cap\{u_1,\ldots,u_s\}|+2|D\cap P|\\
 &\le 2|D|<2\gamma(F)\ln N\le \gamma(F)N^{1/r}.
 \end{aligned}
\]
Consequently,
\[
 \gamma(F)>N^{2/r}.
\]

Foerster~\cite[Theorem~7.1 and Remark~7.1]{foerster2013} proved that if $q>1$ is the minimum cardinality of a $t$-dominating set of a connected graph $F$ of order $N$, then a $t$-dominating set $X$ of $F$ can be obtained in polynomial time by a greedy algorithm such that
\[
 \frac{|X|}{q}
 \le 1+\frac{\ln(Nt/q)}{q\ln(q/(q-1))}
 \le 1+\left(1-\frac{1}{2q}\right)\ln\frac{Nt}{q}.
\]

For $t=1$, it gives $q=\gamma(F)>N^{2/r}>1$. Consequently, a dominating set $S'$ of $F$ can be obtained in polynomial time such that
\[
 \begin{aligned}
 \frac{|S'|}{\gamma(F)}
 &\le 1+\left(1-\frac{1}{2\gamma(F)}\right)
          \ln\frac{N}{\gamma(F)}\\
 &\le 1+\ln\frac{N}{\gamma(F)}\\
 &<1+\left(1-\frac2r\right)\ln N\\
 &\le\left(1-\frac1r\right)\ln N,
 \end{aligned}
\]
where the last two inequalities follow from $\gamma(F)>N^{2/r}$ and $\ln N\ge 2r$, respectively.

Thus in both cases we obtain the desired approximation in polynomial time. This contradicts~\cite[Theorem~7.2]{lieskovsky2023} unless $\mathrm{P}=\mathrm{NP}$.
\end{proof}

The diameter restrictions in Theorem~\ref{thm:inapprox} are best possible. Indeed, every bipartite graph of diameter two is complete bipartite, and every graph of diameter at most one is complete. In both cases,
\[
  \gamma(G)\le 2
  \qquad\Longrightarrow\qquad
  \gc(G)\le 2\gamma(G)\le 4.
\]
Therefore both $\gamma(G)$ and $\gc(G)$ can be computed in polynomial time by checking all subsets of $V(G)$ of cardinality at most four.

Mahendra Kumar and Sadagopan~\cite{mahendrakumar2024} proved that the decision versions of \textsc{Dominating Set}, \textsc{Connected Dominating Set} and \textsc{Total Dominating Set} are NP-complete for star-convex bipartite graphs of diameter three. The construction used in the proof of Theorem~\ref{thm:inapprox} yields the following result.

\begin{corollary}\label{cor:domination}
For every fixed $\varepsilon\in(0,1)$, none of the problems \textnormal{\textsc{Dominating Set}}, \textnormal{\textsc{Connected Dominating Set}} and \textnormal{\textsc{Total Dominating Set}} can be approximated within $(1-\varepsilon)\ln n$ in polynomial time unless $\mathrm{P}=\mathrm{NP}$. This holds even for star-convex bipartite graphs of diameter three and for split graphs of diameter two.
\end{corollary}

\begin{proof}
Using the notation of the proof of Theorem~\ref{thm:inapprox}, put $Q=\{z\}\cup\{a_v:v\in C\}$. The set $Q$ is a dominating set of both $G$ and $G'$. Moreover, it induces a star in $G$ and a clique in $G'$. Since $|Q|\ge 2$, it is a connected dominating set and a total dominating set of both graphs. It follows that, in each case, an algorithm with the stated approximation ratio would yield a dominating set $D$ such that
\[
  |D|\le (1-\varepsilon)|Q|\ln n
       =(1-\varepsilon)(\gamma(F)+1)\ln n.
\]
The remainder of the proof of Theorem~\ref{thm:inapprox} uses only this bound and the fact that $D$ is a dominating set. Hence, the result follows.
\end{proof}

A logarithmic inapproximability bound for \textsc{Dominating Set} on star-convex bipartite graphs was established by Pandey and Panda~\cite[Theorem~3.3]{pandey2019}. More recently, Wang et al.~\cite[Theorem~3]{wang2025} proved that, for every fixed $0<\varepsilon<1$, none of the problems \textsc{Dominating Set}, \textsc{Connected Dominating Set} and \textsc{Total Dominating Set} can be approximated within $(1-\varepsilon)\ln n$ in polynomial time on star-convex bipartite graphs unless $\mathrm{P}=\mathrm{NP}$. Therefore, Corollary~\ref{cor:domination} strengthens their result by restricting the diameter to three.

For split graphs, Corollary~\ref{cor:domination} strengthens the results of Bonomo et al.~\cite[Theorem~6.5]{bonomo2018} for \textsc{Dominating Set} and \textsc{Total Dominating Set} by restricting the diameter to two. For \textsc{Connected Dominating Set} on split graphs of diameter two, Coelho et al.~\cite[Theorem~7]{coelho2017} established an inapproximability bound of $c\ln n$ for every fixed $0<c<1/4$, assuming that $\mathrm{NP}\not\subseteq\mathrm{DTIME}(n^{O(\log\log n)})$. Corollary~\ref{cor:domination} extends this range to $0<c<1$ under the weaker assumption that $\mathrm{P}\ne\mathrm{NP}$.

\section{Equality of domination and certified domination numbers}\label{sec:equality}
We call a graph $G$ a \emph{$\mathcal{DD}_2$-graph} if it has a dominating set $D$ such that $|N_G(v)\setminus D|\ge 2$ for every $v\in D$. Dettlaff et al.~\cite[Theorem~2.1]{dettlaff2019} proved that a connected graph $G$ of order at least three satisfies $\gc(G)=\gamma(G)$ if and only if $G$ has a minimum dominating set $D$ such that $|N_G(v)\setminus D|\ge 2$ for every $v\in D$. Miotk~\cite[Problem~4.1]{miotk2025} asked for a characterization of the $\mathcal{DD}_2$-graphs $G$ for which the equality between the domination number and the certified domination number holds. Raczek and Miotk~\cite[Theorem~1]{raczek2025} proved that it is NP-hard to decide whether $\gc(G)\ne\gamma(G)$ even for graphs with exactly one weak support. By~\cite[Corollary~3.4]{dettlaff2020}, for such graphs
\[
  \gamma(G)\le\gc(G)\le\gamma(G)+1.
\]
We show that distinguishing between equality and inequality remains NP-hard even if, in the latter case, the ratio $\gc(G)/\gamma(G)$ is arbitrarily close to two.

Let $H=(X,\mathcal E)$ be a hypergraph. We call $H$ \emph{$k$-uniform} if $|e|=k$ for every $e\in\mathcal E$. A coloring $f:X\to\{1,2\}$ is called a \emph{panchromatic $2$-coloring} of $H$ if every edge of $H$ contains vertices of both colors. Equivalently,
\[
  \{f(x):x\in e\}=\{1,2\}
  \qquad\text{for every } e\in\mathcal E.
\]

\begin{theorem}\label{thm:equality}
For every fixed $0<\varepsilon<1$, it is NP-hard to distinguish
\[
  \gc(G)=\gamma(G)
  \qquad\text{from}\qquad
  \gc(G)>(2-\varepsilon)\gamma(G),
\]
even for connected star-convex bipartite $\mathcal{DD}_2$-graphs of radius at most three.
\end{theorem}

\begin{proof}
Fix $0<\varepsilon<1$ and choose an integer $t$ sufficiently large so that
\[
  (2-\varepsilon)(t+2)<2(t-1).
\]
It follows from Guruswami and Sinop~\cite[Definition~2.1 and Corollary~2.2]{guruswami2011} with $\mu=1/t$ and sufficiently small $\delta>0$ that, given a $4$-uniform hypergraph $H=(X,\mathcal E)$ of order $N\ge 1$, it is NP-hard to distinguish the following two cases. Since every set of positive weighted density contains at least one edge, we disregard the edge weights.
\begin{enumerate}
\item[(i)] $H$ admits a panchromatic $2$-coloring
\item[(ii)] Every subset of $X$ of cardinality at least $N/t$ contains an edge of $H$.
\end{enumerate}

Put $m=2(t-1)N$. For every $x\in X$, introduce vertices $x_1,x_2,a_x$ and a set $S_x$ of $t$ vertices. For every $e\in\mathcal E$ and $i\in\{1,2\}$, introduce a set $Y_{e,i}$ of $m$ vertices. Let
\[
  X_i=\{x_i:x\in X\}\quad(i=1,2),\qquad
  S=\bigcup_{x\in X}S_x,\qquad
  Y=\bigcup_{e\in\mathcal E}(Y_{e,1}\cup Y_{e,2}).
\]
Construct a bipartite graph $G$ (see Figure~\ref{fig:construction}) with partite sets
\[
  A=\{z\}\cup\{a_x:x\in X\}\cup S\cup Y,\qquad
  B=X_1\cup X_2\cup\{v':v\in S\},
\]
where
\[
\begin{aligned}
  N_G(z)&=X_1\cup X_2, &
  N_G(a_x)&=\{x_1,x_2\},\\
  N_G(v)&=\{x_1,x_2,v'\}\quad(v\in S_x), &
  N_G(y)&=\{x_i:x\in e\}\quad(y\in Y_{e,i}).
\end{aligned}
\]
Since $t$ is fixed, $m=2(t-1)N$ and $|\mathcal E|\le\binom{N}{4}$, the graph $G$ can be constructed in polynomial time. Since every vertex of $G$ is at distance at most three from $z$, it follows that $G$ is connected and $\operatorname{rad}(G)\le 3$. Let $T$ be the star with vertex set $A$ and center $z$. For every $v\in B$, either $z\in N_G(v)$ or $v$ is a leaf. Thus, $N_G(v)$ induces a subtree of $T$, and therefore $G$ is a star-convex graph. Moreover, $A$ is a dominating set of $G$ and
\[
  |N_G(v)\setminus A|=d_G(v)\ge 2\qquad(v\in A).
\]
Hence, $G$ is a $\mathcal{DD}_2$-graph.

\begin{figure}[!htb]
\centering
\begin{tikzpicture}[
  vertex/.style={circle,draw,fill=white,inner sep=0pt,minimum size=17pt},
  small/.style={vertex,minimum size=5pt},
  partA/.style={fill=black, text=white},
  group/.style={draw,rounded corners=6pt}]
  \node[vertex,partA] (z) at (0,0) {$z$};
  \foreach \i/\h in {1/2.6,2/-2.6}{
    \node at (-7.1,\h) {$Y_{e,\i}$};
    \draw[group] (-6.5,\h-0.25) rectangle (6.5,\h+0.25);
    \foreach \j in {0,...,31}
      \node[small,partA] at (-6.2+0.4*\j,\h) {};
  }
  \foreach \x/\a/\d in {p/-5.75/-1,q/-2.5/-1,r/2.5/1,s/5.75/1}{
    \begin{scope}[xshift=\a cm,xscale=\d]
      \node[vertex] (\x1) at (0,1.6) {$\x_1$};
      \node[vertex] (\x2) at (0,-1.6) {$\x_2$};
      \node[vertex,partA] (a\x) at (-0.8,0) {$a_{\x}$};
      \draw (0,2.35)--(\x1)--(a\x)--(\x2)--(0,-2.35);
      \draw[group] (0.65,-0.7) rectangle (1.15,0.7);
      \node at (0.2,0) {$S_{\x}$};
      \draw (\x1)--(0.9,0.7) (\x2)--(0.9,-0.7);
      \foreach \j in {-2,-1,0,1,2}{
        \draw (0.9,0.25*\j)--(1.7,0.25*\j);
        \node[small,partA] at (0.9,0.25*\j) {};
        \node[small] at (1.7,0.25*\j) {};
      }
    \end{scope}
  }
  \foreach \x in {p,q,r,s}
    \draw[preaction={draw=white,line width=2pt}] (\x1)--(z)--(\x2);
\end{tikzpicture}
\caption{The graph $G$ for $X=e=\{p,q,r,s\}$, $\mathcal E=\{e\}$, and $t=5$. The vertices of $A$ are black. A line ending at the boundary of a box represents edges to all vertices inside the box.}
\label{fig:construction}
\end{figure}
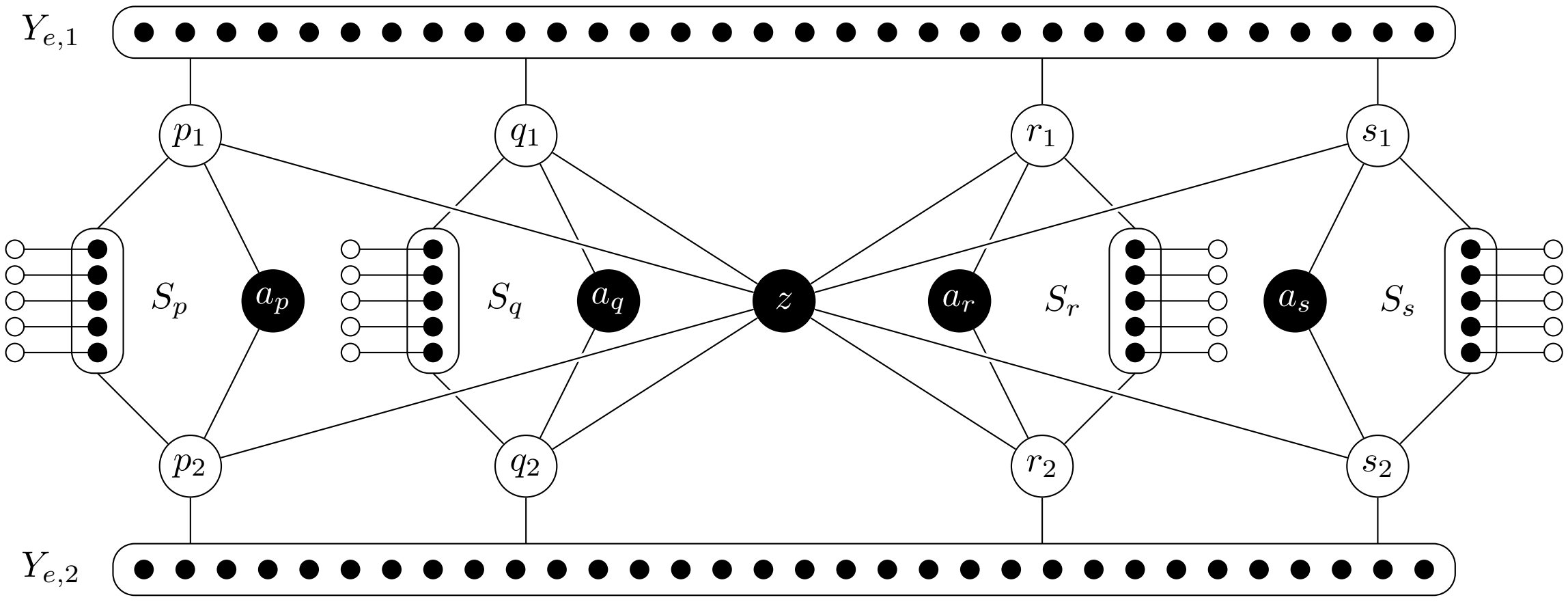

Let $D^*$ be an arbitrary dominating set of $G$. $D^*$ intersects each of the pairwise disjoint sets
\[
  N_G[v']=\{v,v'\}\quad(v\in S),\qquad
  N_G[a_x]=\{a_x,x_1,x_2\}\quad(x\in X),
\]
and consequently,
\[
  |D^*|\ge |S|+|X|=tN+N=(t+1)N.
\]

Since $S\cup X_1\cup X_2$ is a dominating set of $G$, it follows that
\[
  (t+1)N\le\gamma(G)\le |S\cup X_1\cup X_2|=(t+2)N.
\]

We now show that
\[
\begin{aligned}
  \textup{(i)}  &\implies \gc(G)=\gamma(G),\\
  \textup{(ii)} &\implies \gc(G)>(2-\varepsilon)\gamma(G).
\end{aligned}
\]

Suppose that \textup{(i)} holds, and let $f:X\to\{1,2\}$ be a panchromatic $2$-coloring of $H$. Put
\[
  D=S\cup\{x_{f(x)}:x\in X\}.
\]
Every vertex of $X_1\cup X_2$ and every leaf of $G$ has a neighbor in $S$. Moreover, for every $x\in X$, both $z$ and $a_x$ are adjacent to $x_{f(x)}$. Since $f$ is a panchromatic $2$-coloring of $H$, every vertex of $Y$ has a neighbor in $\{x_{f(x)}:x\in X\}$. Therefore, $D$ is a dominating set of $G$. Moreover, for every $x\in X$, it holds that
\[
  N_G(v)\setminus D=\{v',x_{3-f(x)}\}\quad(v\in S_x),
  \qquad
  \{z,a_x\}\subseteq N_G(x_{f(x)})\setminus D.
\]
Hence, every vertex of $D$ has at least two neighbors outside $D$. Therefore, $D$ is a certified dominating set of $G$. It follows that
\[
  (t+1)N\le\gamma(G)\le\gc(G)\le |D|=(t+1)N,
\]
and hence $\gc(G)=\gamma(G)$. For example, in Figure~\ref{fig:construction}, the coloring $f(p)=1$ and $f(q)=f(r)=f(s)=2$ gives
\[
 D=S\cup\{p_1,q_2,r_2,s_2\}
 \qquad\text{and}\qquad
 \gc(G)=\gamma(G)=24.
\]

Suppose now that \textup{(ii)} holds, and let $D$ be a minimum certified dominating set of $G$. Put
\[
  I_i=\{x\in X:x_i\notin D\}\qquad(i=1,2).
\]
If $e\subseteq I_i$ for some $e\in\mathcal E$ and $i\in\{1,2\}$, then
\[
  N_G(y)\cap D=\emptyset\quad(y\in Y_{e,i})
  \quad\implies\quad Y_{e,i}\subseteq D\quad\implies\quad |D|\ge m.
\]
Otherwise, neither $I_1$ nor $I_2$ contains an edge of $H$. By \textup{(ii)}, every subset of $X$ of cardinality at least $N/t$ contains an edge of $H$, and it follows that
\[
  |I_1|, |I_2|<\frac{N}{t}.
\]

Suppose that $v\in S\setminus D$. Since $N_G(v')=\{v\}$ and $D$ is a dominating set of $G$, it follows that $v'\in D$. Hence, $N_G(v')\setminus D=\{v\}$, which contradicts the fact that $D$ is certified. Consequently, $S\subseteq D$.

Moreover, for every $x\in X\setminus(I_1\cup I_2)$ and $v\in S_x$, it holds that
\[
  x_1,x_2\in D\implies N_G(v)\setminus D\subseteq\{v'\}
  \implies v'\in D,
\]
where the last implication follows from $D$ being a certified dominating set of $G$. Consequently,
\[
  |D|\ge tN+t\bigl(N-|I_1\cup I_2|\bigr)
  >tN+t\left(N-\frac{2N}{t}\right)=2(t-1)N=m.
\]
In both cases of \textup{(ii)},
\[
  \gc(G)=|D|\ge m>(2-\varepsilon)(t+2)N\ge(2-\varepsilon)\gamma(G),
\]
where the last two inequalities follow from the choice of $t$ and the fact that $\gamma(G)\le(t+2)N$, respectively.
\end{proof}

It follows from Theorem~\ref{thm:equality} that recognizing the class of graphs considered in Problem~4.1 of Miotk~\cite{miotk2025} is NP-hard even for connected star-convex bipartite graphs.

\section*{Acknowledgments}
This work was supported by the European Commission's Horizon Europe Research and Innovation Programme through the Marie Sk\l odowska-Curie Actions Staff Exchanges (MSCA-SE) under Grant Agreement No.~101182819 (COVER: Combinatorial Optimization for Versatile Applications to Emerging Urban Problems).

This work was supported in part by a grant of access to OpenAI models through the ChatGPT for Academic Researchers program. During the preparation of this work, the author used GPT 6.3 Astra for discussing and developing the results. The author checked all arguments, revised the content as needed, and takes full responsibility for the content of this article.

\bibliographystyle{plain}
\bibliography{bibliography}

\end{document}